\documentclass{ifacconf}

\usepackage{graphicx}      % include this line if your document contains figures
\usepackage{natbib}        % required for bibliography
\usepackage{amsmath, amssymb}

\usepackage{algorithm}
\usepackage{algpseudocode}
\usepackage{algorithmicx}
\usepackage{url}
\algnewcommand{\LineComment}[1]{\State \(\triangleright\) #1}

\newcommand{\ms}{b}

\newcommand{\tr}{\mathrm{tr}}

\newcommand{\tf}{{\theta_f}}
\newcommand{\var}{{\mathrm{Var}}}

\newtheorem{remarkEnv}{Remark}
\newenvironment{remark}[1][]{
  \ifx&#1&%
    \begin{remarkEnv}%
  \else
    \begin{remarkEnv}[#1]%
  \fi
}{\hfill$\blacklozenge$\end{remarkEnv}}

\begin{document}
\begin{frontmatter}

% \title{Detectability of Subtle Anomalies in Dynamical Systems\\via Log-Likelihood Ratio
\title{Detectability Analysis in Linear Gaussian Systems using Finite Memory Detectors
  \thanksref{footnoteinfo}} 

\thanks[footnoteinfo]{This work was partially supported by the Wallenberg AI, Autonomous Systems and Software Program (WASP) funded by the Knut and Alice Wallenberg Foundation.}

\author[First]{Alejandro Penacho Riveiros} 
\author[First]{Matthieu Barreau} 
\author[Second]{Nicola Bastianello}
% \author[First]{Karl H. Johansson}

\address[First]{Digital Futures and KTH Royal Institute of Technology, 
   Stockholm, Sweden (e-mail: {alejpr, barreau}@kth.se).}
\address[Second]{University College London, 
   London, United Kingdom (e-mail: n.bastianello@ucl.ac.uk)}

%% There are a number of predefined theorem-like environments in
%% ifacconf.cls:
%%
%% \begin{thm} ... \end{thm}            % Theorem
%% \begin{lem} ... \end{lem}            % Lemma
%% \begin{claim} ... \end{claim}        % Claim
%% \begin{conj} ... \end{conj}          % Conjecture
%% \begin{cor} ... \end{cor}            % Corollary
%% \begin{fact} ... \end{fact}          % Fact
%% \begin{hypo} ... \end{hypo}          % Hypothesis
%% \begin{prop} ... \end{prop}          % Proposition
%% \begin{crit} ... \end{crit}          % Criterion

\begin{abstract}                % Abstract of 50--100 words
    Industrial control applications require detecting system anomalies as accurately and quickly as possible to enable prompt maintenance.
    Binary hypothesis detectors are effective at detecting predefined model deviations, but their performance is often evaluated experimentally or through simulations, time-consuming in both cases. In this paper, we consider a particular variety of these detectors with finite memory, and develop tools to analyze their effectiveness and robustness analytically. This provides an efficient method for determining which deviations in a system's behavior are more challenging to detect and for tuning the detector's parameters to reduce the risk of false alarms. We test the approach on a stabilized double pendulum, where we show how using a memory of 2 measurements we can reduce the number of measurements required to detect a change in friction by a factor of 1000.
    % tune parameters of the detector and determine what deviations of a system are more challenging 
    % Detectors based on the cumulative log-likelihood ratio are popular, but their effectiveness is often evaluated either experimentally or through simulations. In this paper, we develop the tools to efficiently analyze the effectiveness and robustness of a finite memory detector. For a stabilized double pendulum, we show how effectiveness improves by a factor of 10 to 1000 by keeping a memory of the last 2 measurements, and plateaus afterwards.
\end{abstract}

\end{frontmatter}
%===============================================================================

\section{Introduction}
Industrial process monitoring is essential for ensuring the safe and efficient operation of complex systems such as chemical plants, energy facilities, and manufacturing processes \citep{li_review_2025}. Advances in sensing technologies and the widespread adoption of Internet of Things infrastructures have enabled the collection of large volumes of data from distributed components, providing new opportunities for real-time monitoring and decision-making \citep{reis_industrial_2017}.

The main objective of process monitoring is to detect deviations of the plant from its nominal behavior. Such deviations may arise from component degradation, environmental changes, or external disturbances \citep{jardineReviewMachineryDiagnostics2006}, and can indicate the onset of critical faults, such as early-stage material degradation or sensor drift. Detecting these subtle anomalies, also called incipient faults, reliably and in a timely manner is therefore a key requirement in modern monitoring systems \citep{ding_model-based_2013, dion_anticipation_2024, yang_incipient_2022}.

Early process monitoring assumed static system behavior and uncorrelated observations over time \citep{wald_sequential_1945, pageTestChangeParameter1955}, making them unsuitable for analyzing dynamical systems. The development of modern control theory enabled approaches tailored to such systems using observers \citep{mehraInnovationsApproachFault1971} or parity relations \citep{chowAnalyticalRedundancyDesign1984}. These ideas have spawned a broad collection of techniques that have found success in a wide range of applications \citep{isermann_fault-diagnosis_2011} and, in recent decades, have incorporated ideas from the machine learning community \citep{reis_industrial_2017}. Although this has increased substantially the effectiveness and flexibility of fault detection methods, these techniques have lost some of the interpretability that the statistical grounding provided. As shown by \cite{erikssonMethodQuantitativeFault2013}, such a statistical perspective on Fault Detection and Isolation algorithms, applying concepts such as the KL divergence, can still be relevant for understanding and optimizing them.

% Early approaches to process monitoring led to sequential testing tools based on statistical theory that assumed uncorrelated observations, which is not the case for dynamical systems \citep{wald_sequential_1945, pageTestChangeParameter1955}. The development of modern control theory led to approaches tailored for dynamical systems, such as observers \citep{mehraInnovationsApproachFault1971} or parity relations \citep{chowAnalyticalRedundancyDesign1984}. These techniques apply a control theory framework rather than a statistical one, making use of concepts such as robustness, observability, or invariant subspaces. 
% Recent data-driven approaches have substantially enhanced the capabilities of these techniques, enabling the monitoring of complex systems for which traditional models are not suitable. Although effective, these methods are often only evaluated experimentally, with only some recent attempts at computing the detectability of faults using statistical tools \citep{erikssonMethodQuantitativeFault2013}.

In this paper, we approach fault detection from a statistical perspective to analyze the algorithm's performance analytically, rather than through simulations. We focus on Finite Memory Cumulative Log-Likelihood Ratio (FM-CLLR), a classical approach to hypothesis testing for time series \citep{hamiltonTimeSeriesAnalysis1994}, to obtain approximate analytical expressions for its misclassification rate. This information can then be used to tune algorithms or to determine which anomalies are harder to detect. Our contributions are:
\begin{enumerate}
    \item an approximation to the distribution of the cumulative log-likelihood ratio in the FM-CLLR algorithm.
    \item a local approximation to this distribution, which is used to derive intuitive metrics of the detection capability and robustness of the algorithm.
    \item an analysis of the detection capability of an FM-CLLR as a function of the memory size.
\end{enumerate}

The remainder of the paper is organized as follows. Section~\ref{sec:problem} introduces the detection problem and the FM-CLLR algorithm. Section~\ref{sec:methodology} covers the analysis of this algorithm, deriving formulas to approximate its miss rate and proposing two metrics that quantify the detectability and robustness of the algorithm. In Section~\ref{sec:results}, we investigate the accuracy of the approximations obtained in the previous section, and use the proposed metrics to analyze the impact of the memory size on the detection performance of the FM-CLLR algorithm.

\section{Preliminaries and Problem Formulation} \label{sec:problem}
In this section, we first introduce the model of the system whose deviations we want to detect, and proceed to explain how detection is achieved with the FM-CLLR algorithm. We finish the section by introducing the research questions that we address in the paper.

\subsection{System Model and Binary Hypothesis Testing}
We consider a discrete-time LTI system driven by Gaussian noise, described by
\begin{align}
    \Pi_\theta &: \begin{cases}
        x_{k+1} \hspace{-3mm} &= A_\theta x_k + w_k,
        \\
        y_k &= C x_k + v_k,
    \end{cases} \label{eq:system_model}
    \\
    w_k &\sim \mathcal{N}(0, Q_\theta),
    \quad
    v_k \sim \mathcal{N}(0, R),
\end{align}
where $x_k, w_k \in \mathbb{R}^{n_x}$, $y_k, v_k \in \mathbb{R}^{n_y}$.
The transition matrix $A_\theta$ and covariance of the process noise $Q_\theta$ are both parameterized by a constant status vector $\theta \in \Theta \subset \mathbb{R}^{n_\theta}$. The nominal behavior is given by $\theta=0$, a different value is considered a deviation of the system. LTI systems driven by Gaussian noise are common in practice because they approximate the behavior of systems that have been robustly stabilized around a constant operating point \citep{astromIntroductionStochasticControl1970}. We make the following assumptions regarding $\Pi_{\theta}$:
\begin{enumerate}
    \item The deviations in the model are small, in the sense that $||A_\theta - A_0|| \ll 1$ and $||Q_\theta - Q_0|| \ll 1$. The impact of this difference on the results obtained will be analyzed in Section~\ref{sec:results}.
    \item The system is robustly stabilized, that is, $\rho(A_\theta) < 1$ for all $\theta \in \Theta$.
    \item The system remains detectable under any deviation.
\end{enumerate}

The first two assumptions concern the difficulty of the detection task: large deviations in behavior, or deviations that destabilize a system, can be detected reliably and quickly, rendering a sensitivity analysis unnecessary. The last assumption is required for the detection to be feasible.

In this paper, we consider the binary hypothesis-testing scenario: a system $\Pi_\theta$ produces a sequence of measurements $\{y_k\}_{k=1}^N$, and we have two hypotheses about its status: nominal ($\theta = 0$) or faulty ($\theta = \theta_f$). The objective is to determine, by analyzing the measurements, which hypothesis is more likely to correspond to the system's actual state.

The hypothetical fault $\theta_f$ can be set based on known common faults in the system or on faults that are particularly important to detect. It is common in FDI to consider multiple hypotheses for isolation purposes, in this paper we focus on the binary case for simplicity. We also note that it might be the case that the actual status $\theta$ does not correspond exactly to either the nominal or the faulty hypotheses. We address the impact of such disagreement in Section~\ref{sec:hypothesis-testing}.

% In the binary hypothesis testing setup, we have two hypotheses for the status $\theta$ of the system: either the system is nominal $\theta = 0$ or it behaves with a certain predefined deviation ($\theta = \theta_f$). By observing a sequence of measurements $\{y_k\}_{k=1}^N$, the objective is to decide which of the two hypothesis is more likely to be true. The predefined deviation $\theta_f$ can be set based on known common deviations of the system, or deviations that are of particular interest. It is common in practical settings to consider multiple possible deviations for isolation purposes. For simplicity, we focus on the binary case, as the basic principles are the same. We do, however, consider the possibility that neither the nominal nor the anomalous hypothesis are correct, in order to analyze the impact of this mismatch on the detection.

As the deviations we consider are small in magnitude, we expect that a large number of measurements $N$ will be required before a decision can be made. This motivates our fourth assumption about the problem:
\begin{enumerate}
    \setcounter{enumi}{3}
    \item We analyze a large number of measurements ($N \rightarrow \infty$) before deciding on the system's status.
\end{enumerate}

Multiple algorithms have been developed to tackle this problem, usually involving observers or parity equations \citep{isermann_fault-diagnosis_2011}. In this paper, we focus on the FM-CLLR due to its simplicity and practical applicability. % TODO add some justification

% The usual approach involves designing a metric $S$, updated at each measurement, together with a decision rule that, given the number of measurements analyzed and the current value of the metric, declares the system as nominal, as anomalous, or keeps collecting measurements.

% The metric (TODO) used is the Cumulative Log-Likelihood Ratio (CLLR), in which the probability TODO
% Many deviations can not be detected by analyzing individual measurements, but require also considering the correlation between consecutive outputs. This has lead to two alternatives: observers and finite-memory detectors. 
% For a more practical use, we investigate the Finite-Memory CLLR, in which each measurement is analyzed by conditioning it on the previous $\ms$ measurements, with $\ms$ denoting the memory size.

\subsection{Finite-Memory CLLR}
% The problem of binary hypothesis testing has been studied extensively in the literature, with the standard solution for sequential analysis found in the cumulative log-likelihood ratio:
% The Finite-Memory CLLR keeps a buffer of the last $\ms$ outputs of the system, which are used to compute the conditional probability of the new output. This conditional probability is computed under both the nominal and anomalous hypotheses, and the ratio is added to the running sum, leading to:

The Finite-Memory CLLR is based on the Cumulative Log-Likelihood, the standard method for binary hypothesis testing for time series \citep{basseville_detection_1993}. When a measurement $y_k$ is obtained, its probability is computed under the faulty ($\theta = \theta_f$) and nominal ($\theta=0$) hypotheses, in both cases conditioned on the previous $\ms$ measurements, where $\ms$ is the memory size of the detector. The logarithm of the ratio of these probabilities is added in a recursive sum $S_{\theta_f}(\{y_k\}_{k=1}^N)$, given by
% As measurements are obtained, the algorithm computes their probability conditioned on the previous $\ms$ measurements, where $\ms$ is the memory size of the algorithm. This probability is computed for both the faulty ($\theta=\theta_f$) and the nominal ($\theta=0$) hypotheses, and the logarithm of the ratio is stored in a cumulative sum $S_{\theta_f}(\{y_k\})$ that gets updated with each measurement:
\begin{align}
    S_\tf (\{y_k\}_{k=1}^N) &= \sum_{k=1}^N \log \frac{
        p (y_k| y_{[k-\ms:k-1]}, \Pi_\tf)
    }{
        p (y_k|y_{[k-\ms:k-1]}, \Pi_{0})
    }. \label{eq:llr-first}
\end{align}
In this definition, $p(y_k | y_{[k-\ms:k-1]}, \Pi_\theta)$ is the probability of measurement $k$ being equal to $y_k$, given that the previous $\ms$ measurements were $y_{[k-\ms:k-1]}$ and they all have been produced by system $\Pi_\theta$ in steady state.
After collecting $N^*$ measurements, a decision is made on the status of the system: if $S > 0$, the system is considered faulty, if $S \leq 0$, it is considered nominal.

\begin{remark}
    In a practical setting, it is common to use a threshold $h$ different from $0$ to trade false positive and false negative probabilities. We set the threshold at $0$ for convenience, as its effect on the analysis can be easily accounted by including a $+h$ inside $\Phi$ in \eqref{eq:delta_approx}.
\end{remark}

The probability in \eqref{eq:llr-first} can be computed explicitly since any sequence of measurements $y_{[k_o:k_f]}$ produced by system $\Pi_\theta$ once the effect of the initial conditions has dissipated follows a normal distribution:
\begin{align}
    y_{[k_o:k_f]} = \begin{bmatrix}
        y_{k_f}^\top & y_{k_f - 1}^\top & \cdots & y_{k_o}^\top
    \end{bmatrix}^\top \sim \mathcal{N}(0, \Sigma_{\theta, k_f-k_o+1}^y),
    \label{eq:normal_distr}
\end{align}
where
\begin{align}
    \Sigma_{\theta, k_f-k_o+1}^y := \mathbb{E}_{y \sim \Pi_\theta}[y_{[k_o:k_f]} y_{[k_o:k_f]}^\top].
\end{align}
%TODO: y \sim \Pi means ...
The computation of this covariance matrix is covered in Section~\ref{sec:fms}.
With knowledge of it, we can then compute each conditional probability in \eqref{eq:llr-first} as the sum of a constant factor and a factor quadratic in the last $b+1$ measurements:
\begin{align}
    &\log p (y_k|y_{[k-\ms:k-1]}, \Pi_\theta) = \log \frac{
        p(y_{[k-\ms:k]}|\Pi_\theta)
    }{
        p(y_{[k-\ms:k-1]}|\Pi_\theta)
    }
    \nonumber
    \\ =
    & \log p(y_{[k-\ms:k]}|\Pi_\theta) - \log p(y_{[k-\ms:k-1]}| \Pi_\theta)
    \nonumber
    \\ \overset{\eqref{eq:normal_distr}}{=} %TODO: it comes from (4)
    & \frac{1}{2} \left[
        -n_y(\ms + 1) \log (2\pi) - \log |\Sigma_{\theta,\ms+1}^y| \right.
        \nonumber
        \\ &\quad- y_{[k-\ms:k]}^\top \Sigma_{\theta,\ms+1}^{y^{-1}} y_{[k-\ms:k]}
        \nonumber
        \\
        &
        \quad+ n_y \ms \log (2\pi) + \log |\Sigma_{\theta,\ms}^y|
        \nonumber
        \\ 
        &\quad\left.+ y_{[k-\ms:k-1]}^\top \Sigma_{\theta,\ms}^{y{-1}} y_{[k-\ms:k-1]}
        \right]
    \nonumber
    \\ = &V_\theta + \bar{y}_k^\top \Omega_\theta \bar{y}_k,
\end{align}
where
\begin{align}
    \bar{y}_k &= y_{[k-\ms:k]} = \begin{bmatrix}
        y_{k}^\top & y_{k-1}^\top & \cdots & y_{k-\ms}^\top
    \end{bmatrix}^\top \sim \mathcal{N}(0, \Sigma_{\theta,b+1}^y),
    \nonumber
    \\
    V_{\theta} &= -\frac{n_y}{2} \log[2\pi]  - \frac{1}{2} \log \frac{|\Sigma_{\theta,\ms+1}|}{|\Sigma_{\theta,\ms}|},
    \label{eq:v_theta}
    \\
    \Omega_{\theta} &= \frac{1}{2} \left[
    \begin{bmatrix}
        0 & 0 \\ 0 & \Sigma_{\theta, \ms}^{y^{-1}}
    \end{bmatrix}
    -
    \Sigma_{\theta,\ms+1}^{y^{-1}}
    \right],
    \\
    \Sigma_{\theta,b}^y &= \begin{bmatrix}
        0_{n_y \times n_y \ms} \\ I_{n_y b}
    \end{bmatrix}
    \Sigma_{\theta, b+1}^y
    \begin{bmatrix}
         0_{n_y \ms \times n_y} & I_{n_y b}
    \end{bmatrix}.
    \label{eq:sigma_b}
\end{align}

Using this notation, expression \eqref{eq:llr-first} can be written as
\begin{align}
    &S_\tf (\{y_k\}_{k=1}^N) = \sum_{k=1}^N \log[p_\ms (y_k|\Pi_{\theta_f})] - \log[p_\ms(y_k|\Pi_0)] \nonumber
    \\ = &N (V_{\theta_f} - V_0) + \sum_{k=1}^N \bar{y}_k^\top (\Omega_{\theta_f} - \Omega_0) \bar{y}_k,
    \label{eq:llr-refined}
\end{align}

% After processing $N$ measurements, a decision is made on whether the system is nominal or faulty following a simple rule: if $S > 0$, the system is considered faulty; if $S < 0$, it is considered nominal. The complete process is shown in Algorithm~\ref{alg:orithm}.
% \begin{align}
%     \mathcal{H}(S, N) = \begin{cases}
%         \mathrm{wait} &\quad\mathrm{if}\ N < N_\mathrm{d}
%         \\
%         \mathrm{anomalous} &\quad\mathrm{if}\ N = N_\mathrm{d}\ \mathrm{and}\ S > 0
%         \\
%         \mathrm{nominal} &\quad\mathrm{if}\ N = N_\mathrm{d}\ \mathrm{and}\ S \leq 0
%     \end{cases}\label{eq:decision}
% \end{align}

The algorithm is shown in Algorithm~\ref{alg:orithm}. Implementing it requires knowledge of the covariance of a sequence of $b+1$ measurements defined as $\Sigma_{\theta,b+1}^y$. For ease of reading, we define $\Sigma_\theta:= \Sigma_{\theta,b+1}^y$, and proceed to discuss its computation in the next section.

\subsection{Finite Memory System} \label{sec:fms}
In order to obtain $V_0, V_\theta, \Omega_0$ and $\Omega_\theta$, it is necessary to compute the covariance matrix $\Sigma_\theta$. We achieve this by first defining a system that represents the evolution of a measurement window $\bar{y}_k$, and then computing the covariance of its steady-state output. This extended system is defined as follows:

\begin{align}
    \bar{x}_k &= \begin{bmatrix}
        x_k \\ \bar{y}_k
    \end{bmatrix},
    \qquad
    \bar{A}_\theta = \begin{bmatrix}
        A_\theta & 0_{n_x \times n_y \ms} & 0_{n_x \times n_y}\\
        C A_\theta & 0_{n_y \times n_y \ms} & 0_{n_y \times n_y}\\
        0_{n_y \ms \times n_x} & I_{n_y \ms \times n_y \ms} & 0_{n_y \ms \times n_y}
    \end{bmatrix},
    \nonumber
    \\
    \bar{Q}_\theta &= \begin{bmatrix}
        Q_\theta & Q_\theta C^\top & 0_{n_x \times n_y \ms}
        \\
        C Q_\theta & C Q_\theta C^\top + R & 0_{n_y \times n_y \ms}
        \\
        0_{n_y \ms \times n_x} & 0_{n_y \ms \times n_y} & 0_{n_y \ms \times n_y \ms}
    \end{bmatrix},
    \nonumber
    \\
     \bar{C} &= \begin{bmatrix}
         0_{n_y (\ms+1) \times n_x} & I_{n_y (\ms+1) \times n_y (\ms+1)}
     \end{bmatrix},
     \nonumber
     \\
     \bar{R} &= 0_{n_y (\ms+1) \times n_y (\ms+1)}, \label{eq:sliding-system}
\end{align}

and the covariance of $\bar{y}$ in steady state is obtained as
\begin{align}
    \Sigma_\theta = \Sigma_{\theta,\ms+1}^y = \mathbb{E}_{\bar{y} \sim \bar{\Pi}_\theta} [\bar{y}_k \bar{y}_k^\top] &= \bar{C} \Sigma_{\theta,\ms+1}^x \bar{C}^\top, \label{eq:lyap-steady1}
    \\
    \Sigma_{\theta,\ms+1}^x = \mathbb{E}_{\bar{y} \sim \bar{\Pi}_\theta} [\bar{x}_k \bar{x}_k^\top] &= \bar{A}_\theta \Sigma_{\theta,b+1}^x \bar{A}_\theta^\top + \bar{Q}_\theta. \label{eq:lyap-steady2}
\end{align}

By Assumption 2, the original system is stable, which makes the extended system stable as well, and therefore \eqref{eq:lyap-steady1}-\eqref{eq:lyap-steady2} have a unique solution.
All factors ($V_0$, $V_\tf$, $\Omega_0$, $\Omega_\tf$) are computed offline following the operations described before, so the sum in \eqref{eq:llr-refined} can be computed sequentially as measurements are obtained. The complete FM-CLLR algorithm is presented in Algorithm~\ref{alg:orithm}. %TODO: extended system is used both for computing the covariances and for analysis purposes.

\begin{algorithm}
    \begin{algorithmic}[1]
        \Require $A_\theta, Q_\theta, C, R, \theta_f, N^*, b$
        \LineComment{\textbf{Offline Phase}}
        \State Build $\bar{A}_\theta, \bar{Q}_\theta, \bar{R}, \bar{C}$ for $\theta=0$ and $\theta=\theta_f$.
        \State Obtain $\Sigma_0$ and $\Sigma_{\theta_f}$ using \eqref{eq:lyap-steady1}-\eqref{eq:lyap-steady2}
        \State Compute $V_0, V_{\theta_f}, \Omega_0, \Omega_{\theta_f}$ using \eqref{eq:v_theta}-\eqref{eq:sigma_b}
        \LineComment{\textbf{Online Phase}}
        \State $S \gets 0$
        \State $\bar{y} \gets y_{[1:b+1]}$
        \For{$k \gets b+2, \ldots, N^*$}
            \LineComment{Update the window of measurements}
            \State $\bar{y} \gets [y_k, \bar{y}_{[1:\ms]}]$
            \LineComment{Update the running sum}
            \State $S \gets S +  V_{\theta_f} - V_0 + \bar{y}^\top [\Omega_{\theta_f} - \Omega_0] \bar{y}$
        \EndFor
        \If{$S > 0$}
            \State Declare system as faulty
        \Else
            \State Declare system as nominal
        \EndIf
    \end{algorithmic}
    \caption{FM-CLLR}
    \label{alg:orithm}
\end{algorithm}

\subsection{Problem Statement}
We have so far presented the Finite-Memory CLLR, well known in the time series analysis community \citep{hamiltonTimeSeriesAnalysis1994}, and with a wide range of applications. However, its performance has not been studied extensively, to the best of our knowledge. In particular, the effects of the deviation's direction and magnitude on the algorithm's detection accuracy have not been analyzed, and the memory size $\ms$ is usually set heuristically. This has resulted in an algorithm that works well in practice, but whose performance is only known from experience.

% As a last remark, finite-memory CLLR is usually investigated in a data-driven setting, where the covariance functions are obtained from past data sequences. Our motivation behind applying the method in a model-based setup is two-fold: first, it allows us to obtain results that depend only on the properties of the system and the deviation, without including the effect. In a data-driven approach, we can expect a certain level of mismatch in the covariance functions $\Sigma_\theta$ which degrade the performance of the algorithm. By bypassing this data-driven setup, we consider the ideal case of the covariance functions being perfectly known, given an optimistic result on the data-driven approach.

% Despite the popularity of this approach, some of its aspects have not been analyzed properly. The sensitivity of the method and the window size required for the algorithm to perform satisfactorily are questions usually settled in a heuristic manner. The accuracy of the method depends on two factors: the hyperparameters of the algorithm (namely, the number of measurements analyzed ($N$) and the window size ($b$)) and the properties of the system, both nominal ($\Pi_0$) and anomalous ($\Pi_{\theta_f}$). In this paper, we are interested in studying the relation between these factors, with the objective of providing accurate guidelines for choosing $N$ and $b$.
\begin{figure}
    \centering
    \includegraphics[width=\linewidth]{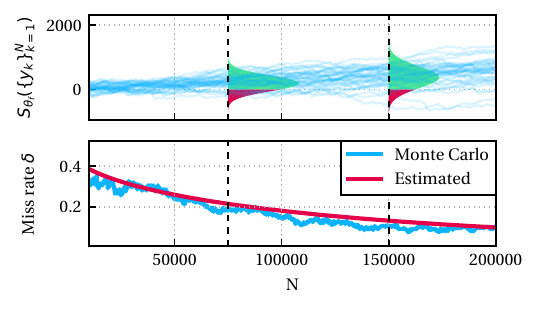}
    \caption{The trajectory of $S_{\theta_f} (\{y_k\}_{k=1}^N)$ as computed in Algorithm~\ref{alg:orithm} is shown for several random experiments (upper plot). In this paper, we approximate the evolution of its distribution $S_{\theta_f} (\{y_k\}_{k=1}^N)$ (depicted as the green-red area) and use it to estimate the evolution of the probability of an incorrect decision ($\delta$, lower plot).}
    \label{fig:process}
\end{figure}
In this paper, we address this knowledge gap by approximating the probability distribution of $S_{\theta_f}(\{y_k\}_{k=1}^N)$ as a function of the number of measurements, fault magnitude and direction, and then relate it to the probability of an incorrect decision (Figure~\ref{fig:process}). This allows us to evaluate the performance of the algorithm cheaply and analyze the impact of memory size on its detection capability.
% \begin{enumerate}
%     \item Characterize the distribution of $S_\tf(y|y\sim \Pi_\theta)$ as a function of the properties of the system, and provide a local approximation.
%     \item Use the local approximation to obtain computationally cheap formulas for the detectability and robustness of a FM-CLLR.
%     \item Investigate the effects of the window size on the metrics derived.
% \end{enumerate}

% Quantifying the behavior of $S$ with changes in i) the system properties (explain what this is); ii) the type of anomaly; and iii) the number of measurements $N$ is instrumental for the analytical derivation of an efficiency metric for the detector. This metric can then be used to analyze the effect of increasing the length of a sliding-window detector, in which the likelihood of a measurement is computed as a function of the previous $\ell$ measurements. 

% To reach this goal, the following sections consider
% \begin{enumerate}
%     \item the characterization of the distribution of $S_\tf(y| y \sim \Pi_\theta)$ as a function of $\theta$, $\tf$ and $N$, and relate it to the probability of a false negative.
%     \item the application of this analysis to the design of a sliding window detector to quantify the effect of the window size on the detection capability.
% \end{enumerate}

\section{Detectability Analysis} \label{sec:methodology}

In this section, we analyze the accuracy of Algorithm~\ref{alg:orithm} as a function of the system under analysis and the faulty hypothesis considered. We first characterize the distribution of $S_{\theta_f} (\{y_k\}_{k=1}^N)$ as a function of the fault under analysis and the number of steps. The resulting formulas are convoluted and do not provide straightforward insights into the properties of the system, so we develop a linearized expression that distinguishes explicitly the effect of the magnitude and the direction of the fault.
Finally, we connect our characterization of $S_{\theta_f}$ to the algorithm's decision rule to estimate how the false-negative rate evolves with the number of measurements processed.

% Note that we do not provide an explicit expression for the effect of the window size on the algorithm. However, the formulas provided allow for TODO a quick evaluation.

\subsection{Non-local Approximation of $S$}\label{sec:llr}
We are interested in analyzing how the cumulative log-likelihood ratio $S_\tf(\{y_k\}_{k=1}^N)$ evolves depending on the alternative hypothesis $\tf$ and the actual status present in the system $\theta$.
% TODO: akward!
% We define the random variable
% \begin{}
%     S_{\theta_f}(\theta) = S_{\theta_f} (\{y\}_{k=1}^N| y \sim \Pi_\theta)
% \end{align}
% to capture the (stochastic) evolution of $S$ in the algorithm.

The distribution of $S_{\theta_f}(\{y_k\}_{k=1}^N)$ can be computed from \eqref{eq:llr-refined} as it involves squaring $\bar{y}_k$, a variable with a normal distribution. Its expression therefore corresponds to a sum of (correlated) $\chi^2$ distributions. By Assumption 4, as we consider a large $N$, we can approximate this sum by a Gaussian distribution using the Central Limit Theorem \citep{ljungSystemIdentificationTheory1998}:
\begin{align}
    S_\tf (\{y_k\}_{k=1}^N | y \sim \Pi_\theta) \stackrel {N \rightarrow \infty} \sim \mathcal{N}\left(N \mu_\tf (\theta), N \sigma_\tf^2 (\theta)\right),
    \label{eq:normal_approx}
\end{align}
where the mean and variance per measurement are defined as
\begin{align}
    \mu_\tf (\theta) &:= \lim_{N \rightarrow \infty} \frac{1}{N} \mathbb{E}_{y \sim \Pi_\theta} [S_\tf (\{y_k\}_{k=1}^N)],
    \\
    \sigma^2_\tf (\theta) &:= \lim_{N \rightarrow \infty} \frac{1}{N} \var_{y \sim \Pi_\theta} [S_\tf (\{y_k\}_{k=1}^N)],
\end{align}
and the expression $y \sim \Pi_\theta$ means that the sequence $\{y_k\}_{k=1}^N$ is produced by \eqref{eq:system_model} in steady state, with randomness entering through $w$ and $v$.
The precision of this approximation will be tested empirically in Section~\ref{sec:results}.

\begin{thm}\itshape
    As $N \rightarrow \infty$, the average and variance per measurement follow
    \begin{align}
        \mu_\tf (\theta) &= V_\tf - V_0 + \tr(M_{\theta_f} \Sigma_\theta), \label{eq:mu_exact}
        \\
        \sigma_\tf^2 (\theta) &= 2
            \tr[M_{\theta_f} \Sigma_\theta M_{\theta_f} \Sigma_\theta] \nonumber\\
            & \qquad + 4 \sum_{\tau = 1}^\infty \tr[M_{\theta_f} \bar{\Gamma}_\theta (\tau) M_{\theta_f} \bar{\Gamma}_\theta (\tau)^\top] \nonumber
        \\ &= 2 \tr[(M_{\theta_f} \Sigma_\theta)^2] + 4 \tr[M_{\theta_f} \bar{C} X_{\theta,\theta_f} \bar{C}^\top], \label{eq:sigma_exact}
    \end{align}
    where
    \begin{align}
        M_{\theta_f} &= \Omega_\tf - \Omega_0,
        \\
        \bar{\Gamma}_\theta (\tau) &= \mathbb{E}[\bar{y}_{k+\tau} \bar{y}_k^\top] = \bar{C} \bar{A}^{\tau-1} F_\theta,
        \\
        F_\theta &= \mathbb{E}\left[\bar{x}_{k+1} \bar{y}_k^\top\right] = \bar{A}_\theta \Sigma_{\theta,b+1}^x \bar{C}^\top,
    \end{align}
    and $X_{\theta,\theta_f}$ solves
    \begin{align}
        X_{\theta,\theta_f} &= \bar{A}_\theta X_{\theta,\theta_f} \bar{A}_\theta^\top + F_\theta M_{\theta_f} F_\theta^\top.
    \end{align} \label{thm:1}
\end{thm}
\vspace{-5mm}
The proof can be found in Appendix~\ref{sec:app-1}.

For a given hypothesis $\theta_f$ and an actual deviation $\theta$, the value of $\mu_{\theta_f}(\theta)$ determines in which direction and how fast $S(\{y_k\}_{k=1}^N)$ will change with each measurement, while $\sigma_{\theta_f} (\theta)$ quantifies how noisy its trajectory is.
%Note that the second term is $0$ when measurements are uncorrelated ($\Gamma_{\theta}(\tau) = 0$), suggesting that correlation of measurements affects the variance of $S$, but not its average drift.

% \begin{remark}
%     If the measurements are uncorrelated, $\Gamma_{\theta}(\tau) = 0$ and therefore \eqref{eq:sigma_exact} reduces to:
%     \[
%         \sigma_\tf^2 (\theta) = 2 \tr[(M_{\theta_f} \Sigma_\theta)^2].
%     \]
% \end{remark}

\subsection{Local Approximation of $S$}
To obtain a more interpretable expression of the evolution of $S_{\theta_f}(\{y_k\}_{k=1}^N)$, we use Assumption 1 to obtain a local approximation of the average and variance for small values of $\theta$. This is accomplished by taking the quadratic expansion of $\mu_{\theta_f}(\theta)$ and $\sigma_{\theta_f}^2(\theta)$ around $\theta = 0$, leading to the following result.
% We are now interested in what is the effect of the direction and magnitude of the deviation $\theta_f$ on its detectability. To obtain a
% The approximation obtained in the previous subsection has to be evaluated at each pair $\theta$ and $\theta_f$ of interest. This is effective for analyzing the algorithm's behavior under specific deviations, but does not provide insight into its overall performance. For this purpose, and motivated by the assumption of small deviations, we linearize \eqref{eq:mu_exact} and \eqref{eq:sigma_exact} to obtain a local approximation to the average and variance of $S_{\theta_f} (\theta)$, 

\begin{thm}\itshape
    For small values of $||\theta||$ and $||\theta_f||$, Equations \eqref{eq:mu_exact} and \eqref{eq:sigma_exact} can be approximated as
    \begin{equation}
        \mu_\tf (\theta) \approx \theta_f^\top \Lambda (\theta  - \frac{1}{2} \theta_f), \quad \sigma^2_{\theta_f} (\theta) \approx \theta_f^\top (\Lambda + \Psi) \theta_f,
        \label{eq:local_approx}
    \end{equation}
    where
    \begin{align}
        [\Lambda]_{ij}
        &=
        \tr\left[
            M_{\partial_i} \Sigma_{\partial_j}
        \right]
        \label{eq:lambda-def}
        \\
        [\Psi]_{i j} &= 2 \left(
            \tr[M_{\partial_i} \bar{C} X_j \bar{C}^\top] + \tr[M_{\partial_j} \bar{C} X_i \bar{C}^\top]
        \right),
        \label{eq:psi-def}
    \end{align}
    where
    \begin{align}
        M_{\partial_i} &= \frac{1}{2} \left[
            \Sigma_0^{-1} \Sigma_{\partial_i} \Sigma_0^{-1}
            -
            \begin{bmatrix}
                0 & 0 \\
                0 & \Sigma_{0,b}^{-1} \Sigma_{b, \partial_i} \Sigma_{0, b}^{-1}
            \end{bmatrix}
        \right],
        \\
        X_i &= \bar{A}_0 X_i \bar{A}_0^\top + F_0 M_{\partial_i} F_0^\top.
    \end{align}
    The matrix $\Sigma_{\partial_i} = \partial \Sigma_\theta/\partial \theta_i$ represents the effect of parameter $\theta_i$ on the steady-state covariance of the measurements, and is computed by linearizing \eqref{eq:lyap-steady1} and \eqref{eq:lyap-steady2}:
    \begin{align}
        \Sigma_{\partial_i} &= \bar{C} \Sigma_{\partial_i}^x \bar{C}^\top ,
        \\
        \Sigma_{\partial_i}^x
        &=
        \bar{A}_0 \Sigma_{\partial i}^x \bar{A}_0^\top + 
        \bar{A}_{\partial_i} \Sigma_{0}^x \bar{A}_0^\top + \bar{A}_0 \Sigma_{0}^x \bar{A}_{\partial_i}^\top + \bar{Q}_{\partial_i},
        \\
        \Sigma_{b, \partial_i} &= \begin{bmatrix}
            0_{n_y \times n_y \ms} \\ I_{n_y b}
        \end{bmatrix}
        \Sigma_{\partial_i}
        \begin{bmatrix}
            0_{n_y \ms \times n_y} & I_{n_y b}
        \end{bmatrix},
    \end{align}
    where
    \begin{align}
        \bar{A}_{\partial_i} =  \partial \bar{A}_\theta/\partial \theta_i, \bar{Q}_{\partial_i} = \partial \bar{Q}_\theta/\partial \theta_i. \label{eq:AQ-diff}
    \end{align}
    \label{thm:2}
\end{thm} 

The proof is in Appendix~\ref{sec:app-2}, and a numerical analysis of the approximation error is provided in the results section.

Once a system $\bar{\Pi}_\theta$ has been defined, \eqref{eq:lambda-def}-\eqref{eq:AQ-diff} can be used to compute $\Lambda$ and $\Psi$. These two matrices will be used in the next section to derive two metrics of the FM-CLLR that provide a representative view of its performance.

\begin{remark}
    Note that the expressions obtained in Theorem~\ref{thm:2} are analogous to those obtained by \cite{basseville_detection_1993} for a pair of Kalman filters. In our case, we have an additional term $\Psi$ for the correlation between measurements.
\end{remark}

\subsection{Hypothesis Testing and Detection Metrics}\label{sec:hypothesis-testing}
%The cumulative log-likelihood is by itself
We proceed to analyze the accuracy of Algorithm~\ref{alg:orithm} to estimate its false negative rate $\delta$. We define a false negative as declaring the system nominal (that is, $S(\{y_k\}_{k=1}^N) < 0$) when its status is actually the faulty one, $\theta_f$. The false negative rate can be computed as
\begin{align}
    \delta &:= P(\mathrm{false\ negative}) = P_{y \sim \Pi_{\theta_f}}(S_{\theta_f}(\{y\}_{k=1}^N) < 0) \nonumber
    \\ &\stackrel{\eqref{eq:normal_approx}}{\approx} P(x < 0 | x \sim \mathcal{N}(N\mu_{\theta_f}(\theta_f), N\sigma_{\theta_f}^2(\theta_f))) \nonumber
    \\
    &= \Phi(- \sqrt{N} \mu_{\theta_f}(\theta_f)/\sigma_{\theta_f}(\theta_f))
    \label{eq:delta_approx}
\end{align}
where $\Phi(\cdot)$ is the cumulative distribution function of the normal distribution. From this expression, we can derive the required number of samples $N^*$ to achieve a desired false negative rate $\delta$:
\begin{align}
    N^* (\delta) = \left[
        \frac{
            \sigma_{\theta_f}(\theta_f)
        }{
            \mu_{\theta_f}(\theta_f)
        }
        \Phi^{-1}(\delta)
    \right]^2
    \approx
    4 
    \frac{
        \theta_f^\top (\Lambda + \Psi) \theta_f
    }{
        \left(\theta_f^\top \Lambda \theta_f\right)^2
    }
    [\Phi^{-1}(\delta)]^2
    \label{eq:N_general}
\end{align}
\vspace{-5mm}

Consider now the case of a deviation of magnitude $||\theta_f||$ acting only on the $i$-th component of the status, so $\theta_f = \varepsilon_f \mathbf{e}_i$, where $\mathbf{e}_i$ is a vector where the $i$-th element is $1$, and the rest are $0$. The required number of samples becomes
\begin{align}
    N_i^*(\delta) &= 4 \frac{
    \mathbf{e}_i^\top (\Lambda + \Psi) \mathbf{e}_i
    }{
        \left[\mathbf{e}_i^\top \Lambda \mathbf{e}_i \right]^2
    } \frac{\left[\Phi^{-1}(\delta) \right]^2}{\varepsilon_f}
    \nonumber
    \\ &= 4 \frac{
    \Lambda_{ii} + \Psi_{ii}
    }{
        (\Lambda_{ii})^2
    } \frac{\left[\Phi^{-1}(\delta) \right]^2}{\varepsilon_f}
    = \bar{N}_i^* \frac{\left[\Phi^{-1}(\delta)\right]^2}{\varepsilon_f},
\end{align}
where $\bar{N}^*_i:= 4(\Lambda_{ii}+\Psi_{ii})/(\Lambda_{ii})^2$ is the \textbf{characteristic sample size} of the parameter $i$, and provides a quantitative measure of how difficult it is to detect a deviation. In particular, it corresponds to the number of samples required to detect a deviation of magnitude $1$ in direction $i$ with a false negative rate of $\Phi(-1) = 15.87\%$.

\begin{remark}
    From the local approximation \eqref{eq:local_approx}, we observe $\mu_{\theta_f}(\theta_f) = -\mu_{\theta_f}(0)$ and $\sigma_{\theta_f}^2 (\theta_f) = \sigma_{\theta_f}^2 (0)$. Plugging these terms into \eqref{eq:delta_approx}, we find that the false positive rate $P_{y \sim \Pi_0} (S_{\theta_f} (\{y_k\}_{k=1}^N) > 0)$ is equal to the false negative rate when using the local approximation. The value of $\delta$ therefore corresponds to the false positive rate as well as the false negative rate for small values of $\theta_f$.
\end{remark}

% With this in place, the first metric we propose is the \textbf{characteristic sample size} $N_i^*$, defined as the number of samples required to detect a deviation of unit magnitude in parameter $i$ with a miss rate of $15.87\%$ (value picked for simplicity, since $\Phi(0.1587) \approx -1$), assuming a correctly tuned hypothesis ($\theta = \theta_f = \mathbf{e}_i$). In this definition, $\mathbf{e}_i$ is a vector where the $i$-th element is $1$, and the rest are $0$. This metric is computed for each deviation $i$ as
% \begin{align}
%     N_i^*
%     &:=
%     4\frac{\mathbf{e}_i^\top (\Lambda + \Psi) \mathbf{e}_i}{[\mathbf{e}_i^\top \Lambda \mathbf{e}_i]^2}
%     \left[\Phi^{-1}(0.1587)\right]^2
%     =
%     4\frac{\Lambda_{ii} + \Psi_{ii}}{\Lambda_{ii}^2},
% \end{align}
% The characteristic sample size can be used to compute the sample size for different miss rates and deviation magnitudes:
% \begin{align}
%     N_{\mathrm{req},i}(||\theta_f||, \delta) &= \left[\frac{\Phi^{-1} (\delta)}{||\theta_f||}\right]^2 N_i^*. \label{eq:N_req}
% \end{align}
% This last expression serves two purposes: first, it is a metric of a detector's sensitivity to a deviation, as a small number implies that a deviation can be detected faster. Second, it provides a straightforward way of tuning the parameter $N$ in the algorithm: for a desired miss rate $\delta$ on a deviation of magnitude $||\theta_f||$ and direction $i$, use \eqref{eq:N_req} to obtain the required number of measurements to make a decision with the given precision.

The computation of $N^*$ assumes the hypothetical faulty status ($\theta_f$) and the actual one ($\theta$) coincide, which might not be the case. We assess the effect of the mismatch on the average drift $\mu_{\theta_f}(\theta)$, since the variance $\sigma_{\theta_f}(\theta)$ does not depend on the actual status $\theta$ in the local approximation. Consider the case that we are interested in detecting a deviation of magnitude $\varepsilon_f \mathbf{e}_i$, but the actual status of the system also includes a nuisance deviation in direction $j$ of magnitude $\varepsilon_\eta$. The relative effect of this nuisance on the average drift of $S_{\theta_f}(\{y_k\}_{k=1}^N)$ will be
\begin{align}
    &\frac{
        \mu_{\theta_f}(\theta_f + \theta_\eta)
        -
        \mu_{\theta_f}(\theta_f)
    }{
        \mu_{\theta_f}(\theta_f)
    } = \frac{
        \theta_f^\top \Lambda (\theta_f + \theta_\eta - \frac{1}{2}\theta_f) - \frac{1}{2}\theta_f^\top \Lambda \theta_f
    }{
        \frac{1}{2}\theta_f^\top \Lambda \theta_f
    }
    \nonumber
    \\ &= 2\frac{\theta_f^\top \Lambda \theta_\eta}{\theta_f^\top \Lambda \theta_f}
    = 2\frac{\varepsilon_f \mathbf{e}_i^\top \Lambda \varepsilon_\eta\mathbf{e}_j}{\varepsilon_f\mathbf{e}_i^\top \Lambda \varepsilon_f \mathbf{e}_i}
    =  2 \frac{\Lambda_{ij}}{\Lambda_{ii}} \frac{\varepsilon_\eta}{\varepsilon_f}
    = \eta_{ij} \frac{\varepsilon_\eta}{\varepsilon_f},
\end{align}

where parameter $\eta_{ij} := 2 \Lambda_{ij}/\Lambda_{ii}$ is the \textbf{relative nuisance factor} of deviation in direction $j$ on the detection of a deviation in the direction $i$. As an example, a value $\eta_{12} = 0.2$ implies that, for a detector designed to detect a unit change in $\theta_1$, an unaccounted change in $\theta_2$ of $-5$ units will neutralize the average drift of the detector, so in the presence of the deviation, the detector will have a 50\% miss rate. A value $\eta_{12}=0$, on the other hand, implies that a change in $\theta_2$ will not affect the detection of a change in $\theta_1$. The parameter is, then, a measure of the fragility of the detector to deviations not considered in the faulty hypothesis.

% TODO: mention that we can do a change of coordinates 
% \begin{remark}
%     These metrics are defined for individual deviation directions, but using a change of coordinates
% \end{remark}

% Several conclusions can be drawn from the function shown above. First, the probability depends on the square root of the number of measurements and on the magnitude of the deviation, scaled by $\Lambda$. Second, the correlation between measurements (quantified by $\Psi$) can be seen as a factor that decreases the effective sample size $N_\mathrm{eff}$.

% \subsection{Summarize previous points in terms of N and B tuning}
% Based on the previous points, there is a relationship between the number of measurements processed and the window length and the T
% 
% We proceed to analyze the metrics on a simple numerical setup, and investigate the effect of larger memory size $\ms$ on them.
% 
% The computational cost of computing the metrics $N_i^*$ and $\eta_{ij}$ for a given system is in the order of milliseconds, making iteration of parameters (memory size or controller gain, for example) feasible for optimization.

\section{Results} \label{sec:results}
In this section, we will use a stabilized inverted double pendulum prone to four possible deviations as our example system. We will first analyze the approximation error obtained using the approaches developed in the previous section. Then, we will use the formulas derived with the local approximation to analyze the sensitivity and robustness of the FM-CLLR for varying memory sizes.\footnote{The code for the experiments can be found in\\ \url{https://github.com/AlejandroPenacho/detectability-fm}}.

\subsection{Numerical Setup}
The example system used in the experiments in this section is an inverted double pendulum stabilized with a proportional controller and sampling at a period $T_s = 0.1s$. The matrices of the system are given by
\begin{align}
    x_k &= \begin{bmatrix}
        \alpha_1 & \alpha_2 & \dot{\alpha}_1 & \dot{\alpha}_2
    \end{bmatrix}
    \\
    A &= \exp\left(0.1\begin{bmatrix}
        0 & I \\
        -M^{-1} (K_p - G) & -M^{-1} D %+(D + K_d)
    \end{bmatrix}\right),
    \\
    C &= \begin{bmatrix}
        I & 0
    \end{bmatrix},
    % Q = 0.1 T_s \begin{bmatrix}
    %     0 & 0 \\ 0 & M^{-1}
    % \end{bmatrix},
    Q = 0.1 T_s I,
    \
    R = 0.01 T_s I.
\end{align}
where
\begin{align}
    M &= \begin{bmatrix}
        (m_1 + m_2) \ell_1^2 + 2 m_2 \ell_1 \ell_2 + m_2 \ell_2^2
        &
        m_2 \ell_1 \ell_2 + m_2 \ell_2^2
        \\
        m_2 \ell_1 \ell_2 & m_2 \ell_2^2
    \end{bmatrix}
    \\
    K_p &= \begin{bmatrix}
        60 & 0 \\ 0 & 20
    \end{bmatrix},
    G = \begin{bmatrix}
        g_1 + g_2 & g_2 \\ g_2 & g_2
    \end{bmatrix},
    D = \begin{bmatrix}
        c_1 & 0 \\ 0 & c_2
    \end{bmatrix},
    \\
    g_1 &= (m_1 + m_2) g \ell_1,\ g_2 = m_2 g \ell_2
    % K_d = \begin{bmatrix}
    %     10 & 0 \\ 0 & 3
    % \end{bmatrix}
\end{align}

The values of $c_1$, $c_2$, $m_1$ and $m_2$ depend on $\theta$, which is defined as
\begin{align}
    \theta &= \begin{bmatrix}
        (c_1 - \bar{c}_1)/\bar{c}_1
        \\
        (c_2 - \bar{c}_2)/\bar{c}_2
        \\
        (m_1 - \bar{m}_1)/\bar{m}_1
        \\
        (m_2 - \bar{m}_2)/\bar{m}_2
    \end{bmatrix},
\end{align}
with $\bar{c}_1 = \bar{c}_2 = 0.05\ \mathrm{Nm}$, $\bar{m}_1 = \bar{m}_2 = 1\ \mathrm{kg}$, $\ell_1 = \ell_2 = 0.5\ \mathrm{m}$ and $g = 9.81\ \mathrm{m/s}^2$.

For this system, computing $\Lambda$ and $\Psi$ for a single system takes an average of 4ms with an Intel\textsuperscript{\textcopyright} Core\textsuperscript{TM} Ultra 7 Processor 165U. It is then possible to quickly estimate the system's detection capability and robustness by iterating over window size or controller gain to minimize the sample size $\bar{N}_i^*$ or the nuisance $\eta_{ij}$.

% \begin{figure}
%     \centering
%     \includegraphics[width=\linewidth]{figures/example.pdf}
%     \caption{Evolution of the miss rate $\delta$ for an increase of the damping coefficient, using a window $b=4$. }
%     \label{fig:placeholder}
% \end{figure}

\subsection{Accuracy of the Approximation}
The metrics derived in Section~\ref{sec:methodology} are based on Theorem~\ref{thm:2} to approximate the miss rate of the algorithm, which is a local approximation of Theorem~\ref{thm:1}. There are therefore two sources of error in this approximation: first, Theorem~\ref{thm:1} approximates the distribution of $S_{\theta_f}(\{y_k\}_{k=1}^N)$ by a Gaussian using the Central Limit Theorem. Second, Theorem~\ref{thm:2} approximates the average and variance of the drift as quadratic in the magnitude of the deviation. The first approximation is based on Assumption 4 ($N \rightarrow \infty$) and is expected to fail for small $N$, while the second is based on Assumption 1, and therefore might not be reliable for large deviations.

\begin{figure}
    \centering
    \includegraphics[width=\linewidth]{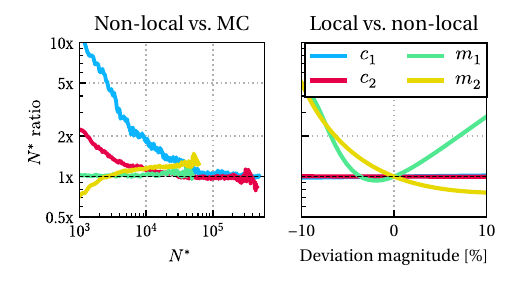}
    \caption{Error in the estimation of the required number of samples using Monte Carlo, non-local approximation, and local approximation. In the left plot, the non-local approximation converges to the MC estimate for large number of samples, while the right plot shows how the local approximation holds for small deviations.}
    \label{fig:error}
\end{figure}

In this section, we examine what values of $N$ and $||\theta||$ make both approximations fail, in order to establish a $N-||\theta||$ region where the results of the paper hold. For this, we compute the required number of samples to achieve a certain miss rate in 3 different ways: using Monte Carlo simulations, using \eqref{eq:N_general} with the non-local approximation (Theorem~\ref{thm:1}), and using \eqref{eq:N_general} with the local approximation (Theorem~\ref{thm:2}). In Figure~\ref{fig:error}, we show the ratio of required samples obtained with the non-local vs Monte-Carlo on the left plot, and the ratio between the local and the non-local approximations on the right plot. In the left plot, we see that the non-local approximation converges to the Monte Carlo when the required number of samples is around $10^{5}$, since at this point the distribution of $S(\{y_k\}_{k=1}^N)$ can be accurately approximated as Gaussian. Below this number, the non-local approximation is not reliable. This is not critical: for the deviations considered here, relatively small sample sizes ($10^3$, for instance) can only achieve miss rates close to 50\%, which are not useful in a practical setting.

In the right plot, we see the effect of the deviation magnitude on the accuracy of the local approximation relative to the non-local one. The ratio goes to $1$ for small deviations, where the local approximation is expected to be accurate. For large deviations, the accuracy depends largely on which parameter is changing: for the damping coefficients $c_1$ and $c_2$, the approximation is accurate for any value between $-10\%$ and $10\%$ (note that the two lines overlap), while for masses $m_1$ and $m_2$, large errors occur at magnitudes of $\pm 5\%$ (either in one or both directions). This provides a reference for how small deviations need to be for the local approximation to hold, and quantifies the robustness of Assumption 1 experimentally.

% We show in Figure~\ref{fig:error} t the error in the required number of samples for both approximations, and how they depend on the deviation being analyzed. As expected, the non-local error falls with larger $N$, while the local error depends on $||\theta_f||$. It is important to note that the local error is very dependent on the anomaly under study. In this example, the mass of the pendulum has a significant effect on the system's natural frequency, and a small change in it can drastically alter the pendulum's behavior, pushing the covariance matrices away from the linear domain.

% In this section, we compare the required number of samples to achieve a certain accuracy. We use a ground truth a Monte Carlo simulation in which we run Algorithm~\ref{alg:orithm} on outputs produced by a system $\Pi_{\theta_f}$, with 5,000 random realizations of noise. We collect the percentage of realizations for which $S < 0$, which constitutes the experimental miss rate, and compare it with the miss rate obtained using (30), computing the $\mu$ and $\sigma$ using the linearization or not. In Figure 1, we show 4 different experiments, in which we consider an increase in the friction coefficient of $1\%$, $2\%$, $3\%$ and $5\%$, and compare the miss rate. In these experiments, we assume the hypothetical anomaly corresponds to the actual anomaly affecting the system ($\theta_f = \theta$), and assumption that will be relaxed later.

\subsection{Analysis of characteristic sampling size}
\begin{figure}
    \centering
    \includegraphics[width=\linewidth]{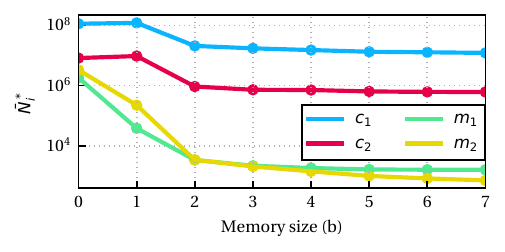}
    \caption{Effect of memory size $b$ on the characteristic sample size of the detector. A reduction of $10$ to $1000$ in the required number of samples can be achieved with a memory size of 2, but beyond this point the detection plateaus, as no additional information is obtained by considering past measurements.}
    \label{fig:detectability}
\end{figure}

With the region of validity of the local approximation settled, we proceed to analyze the performance of the FM-CLLR. We first study the effect of the memory size $\ms$ on the characteristic sample size $N^*$ of the algorithm for different deviations. In Figure~\ref{fig:detectability}, we show the evolution of this metric with the memory size.

The results indicate that the use of memory makes a considerable impact, reducing the required number of measurements by a factor of $10$ to $1000$ depending on the deviation. However, this effect plateaus fairly quickly, suggesting that a memory of $\ms=2$ already achieves good results, with only marginal improvements in detecting mass changes until $\ms=6$ and virtually no improvement in detecting damping changes.

\subsection{Analysis of nuisance parameter}
\begin{figure}
    \centering
    \includegraphics[width=\linewidth]{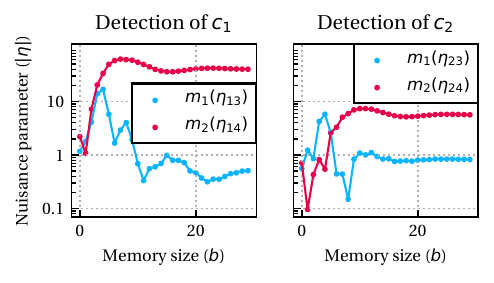}
    \caption{Relative effect of unaccounted deviations on detection ($\eta_{ij}$). A factor above 1 implies that the unaccounted deviation has a stronger effect on the drift of $S_{\theta_f}(\{y_k\}_{k=1}^N)$ than the actual deviation that is being detected.}
    \label{fig:nuisance}
\end{figure}

We now show the nuisance parameter $\eta_{ij}$ in Figure~\ref{fig:nuisance}, focusing on the effect of a deviation of the masses $m_1$ and $m_2$ on the detection of a change in the damping coefficients $c_1$ and $c_2$.

In both cases, a deviation in the mass has an impact ranging from $1$ to $40$, the latter being the effect of $m_2$ on the detection of deviations in $c_1$. This latter value implies that an error in the modeled $m_2$ of $0.025\%$ is enough to make an algorithm designed to detect a change in $c_1$ of $1\%$ drift in the wrong direction. Moreover, unlike the characteristic sample size, the nuisance effect does not necessarily improve with memory size and often worsens. A finite-memory detector may therefore be unsuitable when system parameters are uncertain, and robust observers should be considered instead \citep{frankEnhancementRobustnessObserverbased1991}.

\section{Conclusions}
In this paper, we have derived a computationally efficient method to estimate the detectability and robustness of an FM-CLLR detector for linear systems driven by Gaussian noise. This approach can be used to set the algorithm's parameters (that is, the number of measurements $N$ and memory size $\ms$). The results provide two interesting insights: first, a small memory size can significantly improve detectability, but its effect quickly plateaus. Second, memory size can make the algorithm more fragile, suggesting that robust detector approaches must be applied when there is uncertainty about the system.

From this point, there are two interesting directions of research. First, this analysis method can be applied to observer-based detectors by modifying the definition of the extended system. Second, it is possible to move from the paper's purely model-based setting to a data-driven one by using covariance functions estimated from data rather than models.

% \begin{ack}
% Place acknowledgments here.
% \end{ack}

\section*{DECLARATION OF GENERATIVE AI AND AI-ASSISTED TECHNOLOGIES IN THE WRITING PROCESS}
During the preparation of this work, the authors used Claude to assist with the literature review, mathematical derivations, writing, and debugging. After using this service, the authors reviewed and edited the content as needed and take full responsibility for the publication's content.

\bibliography{cdc26}             % bib file to produce the bibliography
                                                     % with bibtex (preferred)
                                                   
%\begin{thebibliography}{xx}  % you can also add the bibliography by hand

%\bibitem[Able(1956)]{Abl:56}
%B.C. Able.
%\newblock Nucleic acid content of microscope.
%\newblock \emph{Nature}, 135:\penalty0 7--9, 1956.

%\bibitem[Able et~al.(1954)Able, Tagg, and Rush]{AbTaRu:54}
%B.C. Able, R.A. Tagg, and M.~Rush.
%\newblock Enzyme-catalyzed cellular transanimations.
%\newblock In A.F. Round, editor, \emph{Advances in Enzymology}, volume~2, pages
%  125--247. Academic Press, New York, 3rd edition, 1954.

%\bibitem[Keohane(1958)]{Keo:58}
%\newblock \emph{Power and Interdependence: World Politics in Transitions}.
%\newblock Little, Brown \& Co., Boston, 1958.

%\bibitem[Powers(1985)]{Pow:85}
%\newblock Is there a way out?
%\newblock \emph{Harpers}, pages 35--47, June 1985.

%\bibitem[Soukhanov(1992)]{Heritage:92}
%\newblock \emph{{The American Heritage. Dictionary of the American Language}}.
%\newblock Houghton Mifflin Company, 1992.

%\end{thebibliography}

\appendix
\section{}
\subsection{Proof of Theorem 1} \label{sec:app-1}   % Each appendix must have a short title.
We first define $Y = \begin{bmatrix} \bar{y}_1 & \bar{y}_2 & \cdots & \bar{y}_N \end{bmatrix}$, and use the shorthand notation $P_\theta = P_{y \sim \Pi_\theta}$. For a sequence of measurements produced by a system $\Pi_\theta$, the covariance of $Y$ is given by:
\begin{align}
    \Sigma_\theta^Y &= \begin{bmatrix}
        \Gamma_\theta(0) & \Gamma_\theta^\top(1) & \cdots & \Gamma_\theta^\top (N)
        \\
        \Gamma_\theta(1) & \Gamma_\theta(0) & \cdots & \Gamma_\theta^\top (N-1)
        \\
        \vdots & \vdots & \ddots & \vdots
        \\
        \Gamma_\theta(N) & \Gamma_\theta(N-1) & \cdots &  \Gamma_\theta(0)
    \end{bmatrix}, \label{eq:sigma_Y}
    \\
    \Gamma_\theta (\tau) &= \mathbb{E}_\theta [\bar{y}_{k+\tau} \bar{y}_k^\top]
    \nonumber
    \\ &= \begin{cases}
        \bar{C} \Sigma_\theta^x \bar{C}^\top = \Sigma_\theta \quad &\mathrm{if}\ \tau = 0,
        \\
        \bar{C} \bar{A}_\theta^\tau \Sigma_\theta^x \bar{C}^\top \quad &\mathrm{otherwise}.
    \end{cases}
\end{align}

We now take \eqref{eq:llr-refined} and reformulate it using $Y$.
\begin{align}
    S_{\theta_f} (\{y_k\}_{k=1}^N)
    &= N (V_{\theta_f} - V_0) + \sum_{k=1}^N \bar{y}_k^\top M_\theta \bar{y}_k,
    \nonumber
    \\ &= N(V_{\theta_f} - V_0) + Y^\top (I_N \otimes M_\theta) Y
    \nonumber
    \\ &= N(V_{\theta_f} - V_0) + \tr\left[Y^\top (I_N \otimes M_\theta) Y \right]
    \nonumber
    \\ &= N(V_{\theta_f} - V_0) + \tr\left[\bar{M}_{\theta_f} Y Y^\top \right],
\end{align}
where $\bar{M}_{\theta_f} = I_n \otimes M_{\theta_f}$.
The first term in the expression does not depend on $Y$. For the second term, the expectation can be computed as following:
\begin{align}
    \mathbb{E}_\theta \left[
        \tr\left[
            (I_N \otimes M_\theta) Y Y^\top
        \right]
    \right] &= \tr\left[
        (I_N \otimes M_\theta) \mathbb{E}_\theta[Y Y^T]
    \right] \nonumber
    \\ &= \tr\left[
        (I_N \otimes M_\theta) \Sigma_\theta^Y
    \right] \nonumber
    \\ &= \sum_{i=1}^N \tr\left[ M_\theta [\Sigma_\theta^Y]_{ii} \right]
    \nonumber
    \\ &= N \tr\left[ M_\theta \Sigma_\theta \right]
\end{align}
The resulting expectation of $S_{\theta_f}(\theta)$ is then $N(V_{\theta_f} - V_0 + \tr[M_{\theta_f} \Sigma_\theta])$.
For the variance:
\begin{align}
    &\mathrm{Var}_\theta(S_{\theta_f} (\{y_k\}_{k=1}^N)
    = \mathrm{Var}_\theta \left[ \tr[\bar{M}_{\theta_f} Y Y^\top ]\right]
    \nonumber
    \\&= \mathbb{E}_\theta [\tr[\bar{M}_{\theta_f} Y Y^\top]^2]
    -
    \mathbb{E}[\tr[\bar{M}_{\theta_f} Y Y^\top]]^2
    \nonumber
    \\
    &= \mathbb{E}_\theta [\tr[\bar{M}_{\theta_f} Y Y^\top \bar{M}_{\theta_f} Y Y^\top]]
    -
    N^2 \tr\left[M_\theta  \Sigma_\theta\right]^2
\end{align}

We compute the first term of the expression using Isserlis' theorem to deal with the fourth order term:
\begin{align}
    &\mathbb{E}_\theta [\tr[\bar{M}_{\theta_f} Y Y^\top \bar{M}_{\theta_f} Y Y^\top]]
    \nonumber
    \\ &= 
    \tr\left[\bar{M}_{\theta_f} E_\theta\left[ Y Y^\top \bar{M}_{\theta_f} Y Y^\top\right] \right]
    \nonumber
    \\ &=
    \tr\left[
        \bar{M}_{\theta_f}
        \left[
            2 \Sigma_\theta^Y M \Sigma_\theta^Y
            + \tr\left[M \Sigma_\theta^Y]\Sigma_\theta^Y\right]
        \right]
    \right]
    \nonumber
    \\ &=
    \tr\left[
        \bar{M}_{\theta_f}
        \left[
            2 \Sigma_\theta^Y M \Sigma_\theta^Y
            + \tr\left[\Sigma_\theta^Y M]\Sigma_\theta^Y\right]
        \right]
    \right]
    \nonumber
    \\ &= 2\tr\left[\bar{M}_{\theta_f} \Sigma_\theta^Y \bar{M}_{\theta_f} \Sigma_\theta^Y\right]
\end{align}

The last expression can be expanded using structure of $\Sigma_\theta^Y$ from \eqref{eq:sigma_Y}:
\begin{align}
    &\tr\left[
        \bar{M}_{\theta_f} \Sigma_\theta^Y \bar{M}_{\theta_f} \Sigma_\theta^Y
    \right]
    \nonumber
    \\ = &\sum_{i=1}^N \sum_{j=1}^N \tr\left[
        M_{\theta_f} \Gamma_\theta (i-j) M_{\theta_f} \Gamma_\theta^\top (i-j)
    \right]
\end{align}

This last expression requires summing over all blocks in $\Sigma_\theta^Y$. We divide this sum in two parts: the diagonal $D$ and the off-diagonal $T$:
\begin{align}
    D &= \sum_{i=j}^N \tr\left[
        M_{\theta_f} \Gamma_\theta (i-j)
        M_{\theta_f} \Gamma_\theta^\top (i-j)
    \right]
    \nonumber
    \\ &= \sum_{i=1}^N \tr\left[
        M_{\theta_f} \Gamma_\theta (0) M_{\theta_f} \Gamma_\theta (0)
    \right]
    = N \tr\left[M_{\theta_f} \Sigma_\theta M_{\theta_f} \Sigma_\theta \right]
\end{align}
The off-diagonal is computed as follows
\begin{align}
    T &= \sum_{i \neq j}^N \tr\left[
        M_{\theta_f} \Gamma_\theta (i-j)
        M_{\theta_f} \Gamma_\theta^\top (i-j)
    \right]
    \nonumber
    \\ &= 2 \sum_{i=1}^N (N - i) \tr\left[
        M_{\theta_f} \Gamma_\theta (i) M_{\theta_f} \Gamma_\theta^\top (i)
    \right]
    \nonumber
    \\ &= 2 N \sum_{i=1}^N (1 - \frac{i}{N}) \tr\left[
        M_{\theta_f} \Gamma_\theta (i) M_{\theta_f} \Gamma_\theta^\top (i)
    \right]
    \nonumber
    \\
    &\stackrel{N\rightarrow\infty}{=} 2 N \sum_{i=1}^N \tr\left[
        M_{\theta_f} \Gamma_\theta (i) M_{\theta_f} \Gamma_\theta^\top (i)
    \right]
\end{align}

A closed form expression can be obtained by substituting $\Gamma_\theta (\tau) = \bar{C} A_\theta^\tau \Sigma_\theta^x \bar{C}^\top$, so the sum is rewritten as
\begin{align}
    &\sum_{\tau=1}^N \tr\left[
        M_{\theta_f} \bar{C} \bar{A}^\tau \Sigma_\theta^x \bar{C}^\top M_{\theta_f} \bar{C} \Sigma_\theta^x (\bar{A}^\tau)^\top \bar{C}^\top
    \right]
    \nonumber
    \\ &= \sum_{\tau=1}^N \tr\left[
        \bar{C}^\top M_{\theta_f} \bar{C} \bar{A}^\tau \Sigma_\theta^x \bar{C}^\top M_{\theta_f} \bar{C} \Sigma_{\theta}^x (\bar{A}^\tau)^\top
    \right]
    \nonumber
    \\ &= \tr\left[\bar{C}^\top M_{\theta_f} \bar{C} X_{\theta,\theta_f}\right]
\end{align}
where
\begin{align}
    X_{\theta,\theta_f} &= \sum_{\tau=1}^\infty \bar{A}^\tau \Sigma_\theta^x \bar{C}^\top M_{\theta_f} \bar{C} \Sigma_{\theta}^x (\bar{A}^\tau)^\top
    \nonumber
    \\ &= \bar{A} X_{\theta, \theta_f} \bar{A}^\top + \bar{A} \Sigma_\theta^x \bar{C}^\top M_{\theta_f} \bar{C} \Sigma_\theta^x \bar{A}^\top
\end{align}

Adding the constant term to the mean, we obtain the expressions of $\mu_{\theta_f}(\theta)$ and $\sigma^2_{\theta_f}(\theta)$ provided in the theorem.

\subsection{Proof of Theorem 2}\label{sec:app-2}              % Sections and subsections are supported  in the appendices.
We use the standard derivation rules for matrices on \eqref{eq:mu_exact}-\eqref{eq:sigma_exact} to obtain
\begin{align}
    \frac{\partial \mu_{\theta_f}(\theta)}{\partial \theta_i}
    &=
    tr\left[M_{\theta_f} \Sigma_{\partial_i}\right]
    \\
    \frac{\partial \mu_{\theta_f}(\theta)}{\partial {\theta_f}_i}
    &=
    \tr\left[
        \Omega_{\theta_f} \Sigma_{\partial_i} + M_{\partial_i} \Sigma_{\theta}
    \right]
    \\
    \frac{\partial \sigma_{\theta_f}^2 (\theta)}{\partial \theta_i}
    &=
    4 \tr\left[
        M_{\theta_f} \Sigma_{\partial_i} M_{\theta_f} \Sigma_{\theta} + M \bar{C} \frac{\partial X}{\partial \theta_i} \bar{C}^{\top}
    \right]
    \\
    \frac{\partial \sigma_{\theta_f}^2 (\theta)}{\partial {\theta_f}_i}
    &=
    4 \tr\left[
        M_{\partial_i} \Sigma_{\theta} M \Sigma_{\theta} + M_{\partial_i} \bar{C} X_\theta \bar{C}^\top + M \bar{C} X_{\theta,i} \bar{C}^\top
    \right]
\end{align}

All derivatives evaluate to $0$ at the origin ($\theta = \theta_f = 0$), while computing and evaluating the second derivatives at the origin lead to
\begin{align}
    \frac{\partial^2 \mu_{\theta_f}(\theta)}{\partial \theta_i \partial \theta_j}
    \Bigg|_{\theta, \theta_f=0} &=
    0
    \\
    \frac{\partial^2 \mu_{\theta_f}(\theta)}{\partial \theta_i \partial {\theta_f}_j}
    \Bigg|_{\theta, \theta_f=0} &=
    \tr\left[
        M_{\partial_j} \Sigma_{\partial_i}
    \right]
    \\
    \frac{\partial^2 \mu_{\theta_f}(\theta)}{\partial {\theta_f}_i \partial {\theta_f}_j}
    \Bigg|_{\theta, \theta_f=0} &=
    -\tr\left[
        M_{\partial_i} \Sigma_{\partial_j}
    \right]
    \\
    \frac{\partial^2 \sigma^2_{\theta_f}(\theta)}{\partial \theta_i \partial \theta_j}
    \Bigg|_{\theta, \theta_f=0} &=
    0
    \\
    \frac{\partial^2 \sigma^2_{\theta_f}(\theta)}{\partial \theta_i \partial {\theta_f}_j}
    \Bigg|_{\theta, \theta_f=0} &= 0
    \\
    \frac{\partial^2 \sigma^2_{\theta_f}(\theta)}{\partial {\theta_f}_i \partial {\theta_f}_j}
    \Bigg|_{\theta, \theta_f=0} &=
    4 \tr [
        M_{\partial_i} \Sigma_0 M_{\partial_j} \Sigma_0
        +
        M_{\partial_i} \bar{C} X_j \bar{C}^\top
        \nonumber\\
        &\quad+
        M_{\partial_j} \bar{C} X_i \bar{C}^\top
        ]
\end{align}
Since the lower-right block of $\Sigma_0$ is $\Sigma_{0,b}$, a direct computation gives $\tr(M_{\partial_i} \Sigma_{\partial_j}) = 2 \tr(M_{\partial_i} \Sigma_0 M_{\partial_j} \Sigma_0)$.
The quadratic expansion of the terms is then
\begin{align}
    \mu_{\theta_f} (\theta)
    &\approx
    \sum_i \sum_j \frac{\partial^2 \mu_{\theta_f} (\theta)}{\partial \theta_i \partial {\theta_f}_j} \theta_i {\theta_f}_j
    +
    \frac{1}{2}
    \frac{\partial^2 \mu_{\theta_f} (\theta)}{\partial {\theta_f}_i \partial {\theta_f}_j} {\theta_f}_i {\theta_f}_j
    \nonumber
    \\ &= \theta_f^\top \Lambda \theta - \frac{1}{2} \theta_f^\top \Lambda \theta_f
\end{align}
and
\begin{align}
    \sigma_{\theta_f}^2 (\theta)
    &\approx
    \frac{1}{2}
    \sum_i \sum_j \frac{\partial^2 \sigma_{\theta_f}^2 (\theta)}{\partial {\theta_f}_i \partial {\theta_f}_j} {\theta_f}_i {\theta_f}_j
    \\ &= \theta_f^\top (\Lambda + \Psi) \theta_f
\end{align}

% Since the lower-right block of Σ₀ is Σ_{0,b}, a direct computation gives tr(M_∂iΣ_∂j) = 2tr(M_∂iΣ₀M_∂jΣ₀), so (A.21) equals 2Λ_ij + 2Ψ_ij.
 
\end{document}